\documentclass[11pt,letterpaper]{article}

\usepackage[letterpaper,top=1in,bottom=1in,left=1.15in,right=1.15in,headheight=14pt]{geometry}
\usepackage[T1]{fontenc}
\usepackage[sc]{mathpazo}          
\usepackage[scaled=0.90]{helvet}       
\usepackage{amsmath,amssymb,bm}
\usepackage{microtype}
\usepackage{graphicx}
\usepackage[round,authoryear]{natbib}
\usepackage{xcolor}
\usepackage[most]{tcolorbox}
\usepackage{titlesec}
\usepackage[font=small,labelfont={sf,bf,color=accent},labelsep=period]{caption}
\usepackage{fancyhdr}

\definecolor{accent}{RGB}{22,74,122}     
\definecolor{accentlight}{RGB}{236,242,249}
\definecolor{softgray}{RGB}{105,105,105}

\usepackage[colorlinks=true,linkcolor=accent,citecolor=accent,urlcolor=accent]{hyperref}

\titleformat{\section}{\sffamily\Large\bfseries\color{accent}}{\thesection}{0.8em}{}
\titleformat{\subsection}{\sffamily\large\bfseries\color{accent}}{\thesubsection}{0.7em}{}
\titlespacing*{\section}{0pt}{2.6ex plus 1ex minus .2ex}{1.2ex plus .2ex}
\titlespacing*{\subsection}{0pt}{2.0ex plus 1ex minus .2ex}{0.9ex plus .2ex}

\fancypagestyle{plain}{\fancyhf{}\fancyfoot[C]{\small\sffamily\thepage}}

\makeatletter
\renewcommand{\maketitle}{%
  \thispagestyle{plain}%
  \begin{flushleft}
    {\sffamily\small\color{accent}\textsc{Preprint}\par}
    \vspace{0.8ex}
    {\sffamily\bfseries\LARGE\color{black}\@title\par}
    \vspace{1.2ex}
    {\color{accent}\rule{\linewidth}{1.2pt}\par}
    \vspace{1.0ex}
    {\large\@author\par}
    \vspace{0.3ex}
    {\small\color{softgray}Independent Researcher, Houston, USA\quad\textbullet\quad
      \href{mailto:nazari@hydro-science.org}{\texttt{nazari@hydro-science.org}}\par}
  \end{flushleft}
  \vspace{1.5ex}}
\makeatother

\newtcolorbox{abstractbox}{enhanced,breakable,colback=accentlight,colframe=accentlight,
  boxrule=0pt,arc=2pt,left=12pt,right=12pt,top=9pt,bottom=10pt,
  borderline west={2.5pt}{0pt}{accent},fontupper=\small,
  before upper={{\sffamily\bfseries\color{accent}Abstract}\par\smallskip}}

\newcommand{\backmatter}[1]{\par\medskip\noindent{\sffamily\bfseries\small\color{accent}#1.}\enspace}

\newcommand{\Fro}{\mbox{\textit{Fr}}}
\newcommand{\mathsfbi}[1]{\boldsymbol{\mathsf{#1}}}

\title{A family of transcritical exact solutions for the 2D nonlinear shallow water equations: draining vortex inspired by a black hole}
\author{Behzad Nazari}
\date{}

\begin{document}
	\maketitle

\begin{abstractbox}
The 2D shallow water equations are the most widely used governing equations for flood modelling. Exact solutions are essential for verifying their solvers, as such solutions are free of scale effects and uncertainties inherent in measured data. To our knowledge, no exact solution has smooth 2D transcritical flow on a flat bed, where the emergence of flow regimes can be decoupled from topographic forcing. We adopt the draining vortex, a rotating black-hole analogue whose convergence causes a transcritical transition on a flat bed. Under the constant-discharge assumption of standard vortex models, no smooth steady transcritical solution exists. To remedy this, we include a distributed sink in both the continuity and momentum equations, assuming the sink removes the flow with its local velocity. The equations then reduce to conservation of total head and circulation, giving exact solutions with a smooth transcritical transition and a dry core reached at finite speed. As the solutions are exact, any difference from numerical results is purely the scheme's error. We also present exact solutions for incremental variants that test conditions reported as challenging for flood models to treat: a reversed sink for a white hole analogue, with a rotating hydraulic jump under certain far-field boundary conditions; a bed step for abrupt topography; uniform translation for an unsteady moving wet/dry front; and friction, including a spatially varied Manning roughness, for which the circulation is prescribed instead of the sink. A further unsteady 2D benchmark is obtained for wave propagation over the proposed transcritical vortex solution.
\end{abstractbox}
	
	\section{Introduction}
	\label{sec:introduction}
In a draining vortex, long surface waves are the analogue of light, and the background flow carries them as curved spacetime carries light around a black hole. Inside the horizon the radial inflow is faster than the waves, and no disturbance can escape. Surrounding the horizon is the ergoregion, where even waves that still escape outward cannot propagate against the rotation \citep{Visser1998,Schutzhold2002}. These analogies rest on a vortex of approximately uniform depth and constant discharge. As we show in \S\,\ref{sec:methodology}, such a flow does not satisfy the shallow water equations, and over a flat bed it admits no smooth steady transcritical solution. The flow must then adjust in time or in space. It can become unsteady, for example with a moving bore or a falling upstream level. It can remain steady but lose smoothness at a stationary hydraulic jump. Or its discharge can vary in space, as in spatially varied flow. \citet{Churilov2019} instead obtained a smooth critical transition by shaping the bed to deepen toward the drain, at the cost of a bed that is singular at the centre.

Here we keep the bed flat and let the discharge vary in space with a distributed sink. The removed flow leaves with the local velocity and carries its momentum with it, as in De Marchi's classical analysis of side weirs \citep{DeMarchi1934}. The velocity of the remaining flow is therefore unchanged by the removal, and the total head and the circulation are conserved. In dimensionless form, the solutions depend on only two parameters, the circulation and the relative width of the sink. The equations admit closed-form solutions with a smooth 2D transcritical transition: the flow crosses critical depth at a horizon, which lies inside an ergoregion, and ends at a dry core reached at finite speed (figure~\ref{fig:overview}). Reversing the sink gives a white hole, whose outflow can end in an exact rotating hydraulic jump. A bed step, uniform translation and friction give further exact solutions. To our knowledge, no exact 2D solution of the shallow water equations with these properties has been reported before.

The shallow water equations are the most widely used governing equations for flood modelling, yet exact solutions for verifying numerical models remain scarce: most are 1D or rely on simplifying assumptions \citep{Delestre2013,martinez2018towards}. Experimental datasets are dimensional and may be affected by scale effects. A robust flood model must handle transcritical flows and hydraulic jumps, complex topography, wetting and drying, and roughness \citep{liang2010flood,wang20112d}. Verifying all of these requires many separate benchmarks, each with its own geometry and data requirements, in addition to experimental tests.

The families proposed here represent transcritical flow, a hydraulic jump, a bed discontinuity, wetting and drying, and friction within a single geometry. They reduce the number of separate benchmarks required and allow validation against observed flows to begin at an earlier stage of model development.
	
	\section{The exact solutions}
	\label{sec:methodology}
	
	We consider the 2D shallow water equations on a flat, frictionless bed with a distributed sink $S(\boldsymbol{x})\ge 0$ that removes flow at the local velocity,
	\begin{equation}
		\partial_t h + \nabla\cdot(h\boldsymbol{u}) = -S, \qquad
		\partial_t(h\boldsymbol{u}) + \nabla\cdot(h\boldsymbol{u}\otimes\boldsymbol{u}) + \nabla\big(\tfrac12 g h^2\big) = -S\,\boldsymbol{u},
		\label{eq:swe}
	\end{equation}
	where $h$ is the depth, $\boldsymbol{u}$ the depth-averaged velocity and $g$ the gravitational acceleration. Combining these two equations cancels $-S\boldsymbol{u}$ and for $h>0$,
\begin{equation}
	\partial_t\boldsymbol{u} + (\boldsymbol{u}\cdot\nabla)\boldsymbol{u} + g\nabla h = 0 .
	\label{eq:primitive}
\end{equation}

 For steady axisymmetric flow with $u=-q/(rh)$ and $v=\Gamma/r$, let $q=-rhu$ be the radial flux per radian, with far-field value $q_\infty$, $\Gamma$ the circulation per radian (positive counterclockwise) and $H$ the total head. The depth at any radius is a root of the cubic:
 
 \begin{equation}
 	gh + \frac{q^2}{2r^2h^2} + \frac{\Gamma^2}{2r^2} = gH ,
 	\label{eq:cubic}
 \end{equation}
 where the three terms on the left are the hydrostatic, radial kinetic and swirl contributions needed to sustain depth $h$. The left-hand side is smallest at the critical depth $h_*=(q^2/gr^2)^{1/3}$, where $\Fro_r=|u|/\sqrt{gh}=1$. Its value there is the needed head $G$, the least head that can carry the discharge $q$ at radius $r$ with circulation $\Gamma$:
 \begin{equation}
 	G(r) = \tfrac32 g h_* + \frac{\Gamma^2}{2r^2}, \qquad G'(r) = g h_*\left(\frac{q'}{q} - \frac1r\right) - \frac{\Gamma^2}{r^3}.
 	\label{eq:G}
 \end{equation}
 The depth equation is therefore a comparison of the available head $gH$ with the needed head $G$. Where $G<gH$, two depths exist, one subcritical and one supercritical. Where $G=gH$, the two depths coincide, and the depth profile has a vertical tangent. Where $G>gH$, no steady flow exists.
 
 With constant discharge, the slope of the needed head, $G'=-gh_*/r-\Gamma^2/r^3$, is negative, and the needed head increases towards the centre, because the same discharge through a smaller circumference requires more radial kinetic energy and the swirl term $\Gamma^2/2r^2$ grows without bound as $r\to0$. At some radius the needed head therefore reaches the available head, and the two depths merge at critical depth. Inside this radius no steady flow exists. For this reason the classical point sink has no steady transcritical solution.
 
 Distributing the sink over an annulus makes the discharge decrease towards the centre instead of remaining constant. The term $gh_*q'/q$ is then the only positive contribution to $G'$, because a smaller discharge requires less energy. Inside the sink, the needed head can therefore reach a maximum, where the growing swirl term and the decreasing discharge term balance. For the profile to pass smoothly through critical depth, the available head must equal the needed head at the crossing, $gH=G(r_h)$. Because a steady flow exists on both sides of the crossing, the needed head there is below the available head, $G<gH$. Since the two are equal at the crossing, the crossing must be a maximum of $G$, $G'(r_h)=0$. The condition $G'(r_h)=0$ fixes the horizon radius, and $gH=G(r_h)$ then fixes the head. The crossing radius $r_h$ is the horizon.
 
 The surface gravity of the horizon is the rate at which the wave speed $c=\sqrt{gh}$ exceeds the inflow speed $|u|$ with increasing distance from the horizon:
 \begin{equation}
 	\kappa=\frac{\mathrm{d}(c-|u|)}{\mathrm{d}r}\bigg|_{r_h}=\sqrt{-\tfrac34G''(r_h)} .
 	\label{eq:kappa}
 \end{equation}
 Near $r_h$, the depth follows one of two lines, $h-h_*(r_h)=\lambda\,(r-r_h)$, with
 \begin{equation}
 	\lambda_\pm = h_*' \pm \frac{2\kappa\,h_*}{3\,c_h}, \qquad c_h=\sqrt{gh_*(r_h)} .
 	\label{eq:saddle}
 \end{equation}
 The transcritical solution follows $\lambda_+$, the only branch that is supercritical for $r<r_h$ and subcritical for $r>r_h$.
 
\begin{figure}
		\centering
		\includegraphics[width=0.7\textwidth]{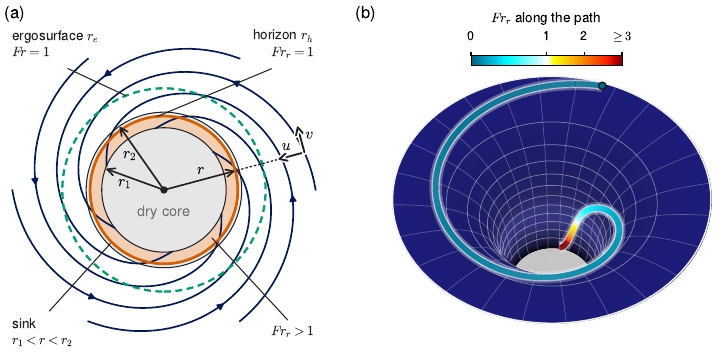}
		\caption{Draining vortex. (\textit{a}) Plan view: waves cannot move outward inside the horizon $r_h$ ($\Fro_r=1$) or against the rotation inside the ergosurface $r_e$ ($\Fro=1$). (\textit{b}) Exact particle path for swirl parameter $s=2.0$ and radius ratio $\rho=r_1/r_2=0.8$ (\S\,\ref{sec:methodology}), coloured by $\Fro_r$.}
		\label{fig:overview}
	\end{figure}

 Outside the horizon $\Fro_r<1$, and waves can still escape. The swirl, however, makes the total Froude number $\Fro=\sqrt{u^2+v^2}/\sqrt{gh}$ larger than $\Fro_r$, and where $\Fro>1$ no wave can travel against the flow, even one that escapes. The boundary of this region, where $\Fro=1$, is the ergosurface $r_e$ (figure~\ref{fig:overview}).

The sink is defined by the discharge, which increases from zero at $r_1$ to $q_\infty$ at $r_2$, with $S=q'/r$. A smooth step of degree $2k+1$ makes $q$ of $C^k$ and $S$ of $C^{k-1}$. We use the quintic step,
\begin{equation}
	q=q_\infty P(\xi), \qquad P(\xi) = \xi^3(10-15\xi+6\xi^2), \qquad \xi = \min\!\Big[\max\!\Big(\frac{r-r_1}{r_2-r_1},0\Big),1\Big],
	\label{eq:flux}
\end{equation}
which makes $q$ and $h$ of class $C^2$ and $S$ of class $C^1$. With $a=H-\Gamma^2/(2gr^2)$, the roots of (\ref{eq:cubic}) are
	\begin{equation}
		h = \frac{a}{3}\Big[1+2\cos\Big(\phi-\frac{2\pi k}{3}\Big)\Big], \qquad \phi = \frac13\arccos\!\Big(1-\frac{27h_*^3}{4a^3}\Big),
		\label{eq:hsol}
	\end{equation}
	with $k=0$ (subcritical) for $r\ge r_h$, $k=1$ (supercritical) for $r_1<r<r_h$, and $h=0$ for $r\le r_1$. At the dry edge the depth vanishes as $(r-r_1)^3$ while $|u|\to\sqrt{2gH-\Gamma^2/r_1^2}$ and the total speed tends to $\sqrt{2gH}$, so the flow reaches the edge at the largest speed the head allows, and $q(r_1)=0$ ensures that none enters the core. At $r_h$, $\phi=\pi/3$ and both branches of (\ref{eq:hsol}) equal $h_*$; the third root is negative. The ergosurface is where $h=\frac23H$ on the subcritical branch, so $r_e\ge r_h$.
	
\begin{figure}
		\centering
		\includegraphics[width=0.7\textwidth]{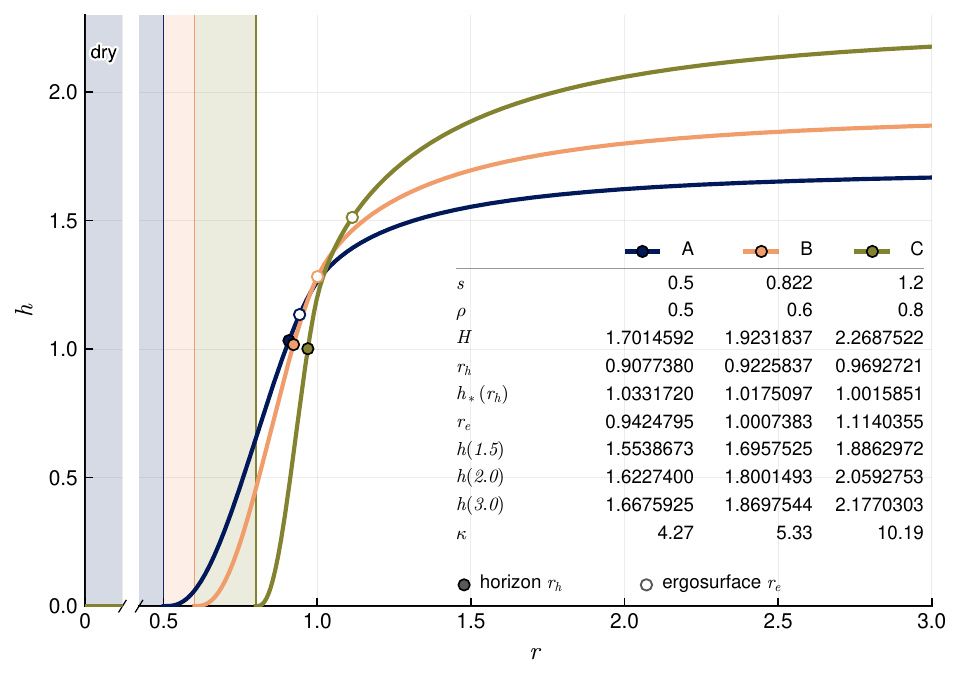}
		\caption{Reference cases in units $g=r_2=q_\infty=1$, with exact values. To convert to SI, multiply lengths by $r_2$, depths by $h_c=(q_\infty^2/g r_2^2)^{1/3}$ and $\kappa$ by $\sqrt{g h_c}/r_2$.}
		\label{fig:solution}
	\end{figure}

	The equations are unchanged under independent rescaling of horizontal lengths and depths, so the five inputs $\Gamma$, $q_\infty$, $r_1$, $r_2$ and $g$ enter only through
	\begin{equation}
		s = \frac{\Gamma}{r_2^{2/3}(g q_\infty)^{1/3}}, \qquad \rho = \frac{r_1}{r_2}.
		\label{eq:params}
	\end{equation}
	The swirl parameter $s$ is the ratio of the swirl speed at $r_2$ to the critical wave speed there, and $\rho$ is the relative sink width.  A thin sink ($\rho\to1$) makes $q'/q$, and hence the sink term in $G'$, large, giving a pronounced maximum of $G$ and a large surface gravity. A wide sink ($\rho\to0$) moves the dry edge toward the axis. Stronger swirl therefore requires the flow to be removed further from the axis. In units $g=r_2=q_\infty=1$, with $\xi_h$ the position of the horizon within the sink and $r_h=\rho+(1-\rho)\xi_h$, the boundary of the admissible region is
	\begin{equation}
		\begin{gathered}
			\big[r_hP'(\xi_h) - (1-\rho)P(\xi_h)\big]\,\xi_h\big[2\rho+(1-\rho)\xi_h\big] = 3\rho^2P(\xi_h),\\
			s^2 = r_h^{4/3}P^{2/3}\left[\frac{r_hP'}{(1-\rho)P}-1\right],
		\end{gathered}
		\label{eq:admissible}
	\end{equation}
	traced as $\xi_h$ runs over $(0,1)$; smooth solutions exist for $\rho$ above this curve. Figure~\ref{fig:solution} gives three reference cases in units $g=r_2=q_\infty=1$.
	
	\subsection{White hole, hydraulic jump, bed step and translation}
	
\begin{figure}
		\centering
		\includegraphics[width=\textwidth]{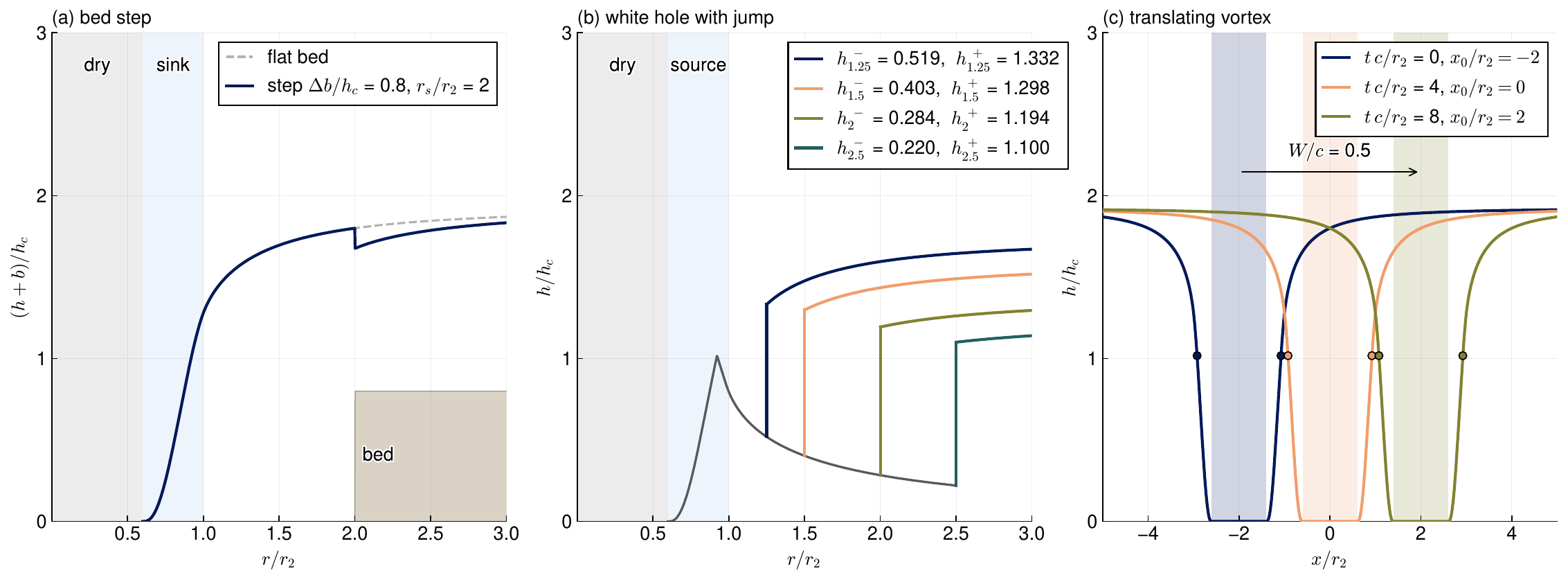}
		\caption{Exact variants of Case B: (\textit{a}) bed step $\Delta b=0.8$ at $r_s=2$; (\textit{b}) $S\to-S$, with jumps at $r_j=1.25$, 1.5, 2 and 2.5; (\textit{c}) translating vortex, $W=0.5$. To convert to SI, with $h_c=(q_\infty^2/g r_2^2)^{1/3}$ and $c=\sqrt{g h_c}$, multiply lengths by $r_2$, depths by $h_c$, velocities by $c$ and time by $r_2/c$.}
		\label{fig:variants}
	\end{figure}

	Figure~\ref{fig:variants} shows three further exact solutions obtained from Case~B. In each, the sink still cancels from (\ref{eq:primitive}), so the construction above applies unchanged. Reversing the sink into a source reverses $u$ and leaves $h$, $v$, $H$ and the values of figure~\ref{fig:solution} unchanged. The horizon becomes the analogue of a white hole. Near $r_h$, $c-u\simeq\kappa(r-r_h)$, so a long wave travelling inward against the outflow, with speed $u-c$ and conserved frequency $\omega$, never reaches $r_h$: its distance from $r_h$ decreases as $\mathrm{e}^{-\kappa t}$, its wavenumber $k=\omega/(c-u)$ increases as $\mathrm{e}^{\kappa t}$, and the amplitude $w$ of the incoming Riemann variable obeys $\mathrm{d}w/\mathrm{d}t=(\kappa-\mathrm{i}m\Omega_h)w$, with $\Omega_h=\Gamma/r_h^2$, so that it grows as $\mathrm{e}^{\kappa t}$. The smooth white hole is therefore linearly unstable to any disturbance arriving from outside, and without dispersion such a disturbance steepens into a jump, consistent with the identification of the circular hydraulic jump as a white hole \citep{Jannes2011}. In a dispersive model such as the Green--Naghdi equations, the compressed waves would instead form a train of short undulations, seen as rings around the horizon. Their absence here is a limitation of the shallow water equations, not a property of the solution. Beyond $r_h$ the source flow can remain supercritical up to a radius $r_j$ and jump there. With $h^-$ and $h^+$ the depths just inside and outside $r_j$, mass, radial momentum and circulation are conserved across the jump, so that
	\begin{equation}
		\frac{h^+}{h^-} = \tfrac12\Big(\sqrt{1+8\Fro_{r,-}^2}-1\Big), \qquad gH_2 = gh^+ + \tfrac12u_+^2 + \frac{\Gamma^2}{2r_j^2} < gH,
		\label{eq:jump}
	\end{equation}
	and outside $r_j$ the depth is the subcritical root of (\ref{eq:cubic}) with $H_2$ in place of $H$, which exists provided $G(r)\le gH_2$ for all $r\ge r_j$. The far field depth thus determines $r_j$. Incoming waves cannot propagate upstream through the supercritical flow between $r_h$ and $r_j$, so they never reach the horizon. Unlike the circular jump of \citet{Ketcheson2022}, both sides of the jump are closed-form and the flow rotates.
	
	Over a bed $b(r)$, the head relation becomes $g(h+b)+\tfrac12(u^2+v^2)=gH$, so $G$ gains the term $gb$. Flux, circulation and head are continuous across a step, and the flow remains subcritical across a step of height $\Delta b$ at $r_s$ provided $\Delta b<H-G(r_s)/g$, which is 0.894 at $r_s=2$ for Case~B. Finally, on a flat bed the equations are unchanged in a frame moving at constant velocity $\boldsymbol{W}$, so $h_0(\boldsymbol{x}-\boldsymbol{W}t)$, $\boldsymbol{u}_0(\boldsymbol{x}-\boldsymbol{W}t)+\boldsymbol{W}$ and $S_0(\boldsymbol{x}-\boldsymbol{W}t)$ form an exact unsteady solution with a moving wet/dry front, as for the travelling vortices of \citet{Ricchiuto2021}.
	
	\section{Exact solutions with friction}
	\label{sec:friction}
	
With linear bottom friction, the momentum equation in (\ref{eq:swe}) gains the term $-\mu\,h\boldsymbol{u}$, and since the sink still cancels, (\ref{eq:primitive}) becomes
\begin{equation}
	\partial_t\boldsymbol{u} + (\boldsymbol{u}\cdot\nabla)\boldsymbol{u} + g\nabla h = -\mu\,\boldsymbol{u} .
	\label{eq:primfric}
\end{equation}
The circulation is then no longer constant, and we write $\Gamma(r)=rv$. For steady axisymmetric flow, the continuity equation and the azimuthal and radial components of (\ref{eq:primfric}) give
\begin{equation}
	q' = rS, \qquad u\,\Gamma' = -\mu\,\Gamma, \qquad \big(\tfrac12u^2 + gh\big)' = \frac{\Gamma^2}{r^3} - \mu u .
	\label{eq:fric}
\end{equation}
The head, defined by $gH = gh + \tfrac12(u^2+v^2)$, decreases along the flow, $gH' = -\mu(u^2+v^2)/u$, and the depth no longer follows from the cubic (\ref{eq:cubic}).

Writing $\psi = \ln\Gamma$, the azimuthal equation gives $u = -\mu/\psi'$ and $h = q\psi'/(\mu r)$, and the radial equation becomes
\begin{equation}
	\frac{\mathrm{d}}{\mathrm{d}r}\left[\frac{\mu^2}{2\psi'^2} + \frac{g\,q\,\psi'}{\mu\,r}\right] = \frac{\mathrm{e}^{2\psi}}{r^3} + \frac{\mu^2}{\psi'} .
	\label{eq:psi}
\end{equation}
For a prescribed sink, and hence a prescribed $q$, (\ref{eq:psi}) is a second-order nonlinear equation for $\psi$, which admits no closed form for a general $q$. For a prescribed $\psi$, it is linear in $q$, and its right-hand side is independent of $q$. We therefore prescribe the circulation instead of the sink. For any $\Gamma(r)$ that increases with $r$, a single quadrature gives
\begin{equation}
	u = -\frac{\mu\,\Gamma}{\Gamma'}, \qquad
	gh = \tfrac12\big(u_1^2 - u^2\big) + \int_{r_1}^{r}\left(\frac{\Gamma^2}{\tilde r^3} - \mu u\right)\mathrm{d}\tilde r, \qquad
	q = -rhu, \qquad S = \frac{q'}{r},
	\label{eq:inverse}
\end{equation}
where $u_1 = u(r_1)$, so that $h(r_1) = q(r_1) = 0$ and the core $r<r_1$ is dry. The solution is admissible wherever $h>0$ and $S\ge 0$. The horizon lies where $\Fro_r = 1$.

For example, $\Gamma = A\,r^{3/2}\mathrm{e}^{\beta r}$, with constants $A$ and $\beta$, gives
\begin{equation}
	u = -\frac{\mu r}{\tfrac32 + \beta r}, \qquad v = A\,r^{1/2}\mathrm{e}^{\beta r}, \qquad gh = f(r) - f(r_1),
\end{equation}
\begin{equation}
	f(r) = \frac{A^2\mathrm{e}^{2\beta r}}{2\beta} + \frac{\mu^2}{\beta}\left[r - \frac{3}{2\beta}\ln\big(\tfrac32 + \beta r\big)\right] - \frac{u^2}{2} .
	\label{eq:fricexample}
\end{equation}

\begin{figure}
	\centering
	\includegraphics[width=\textwidth]{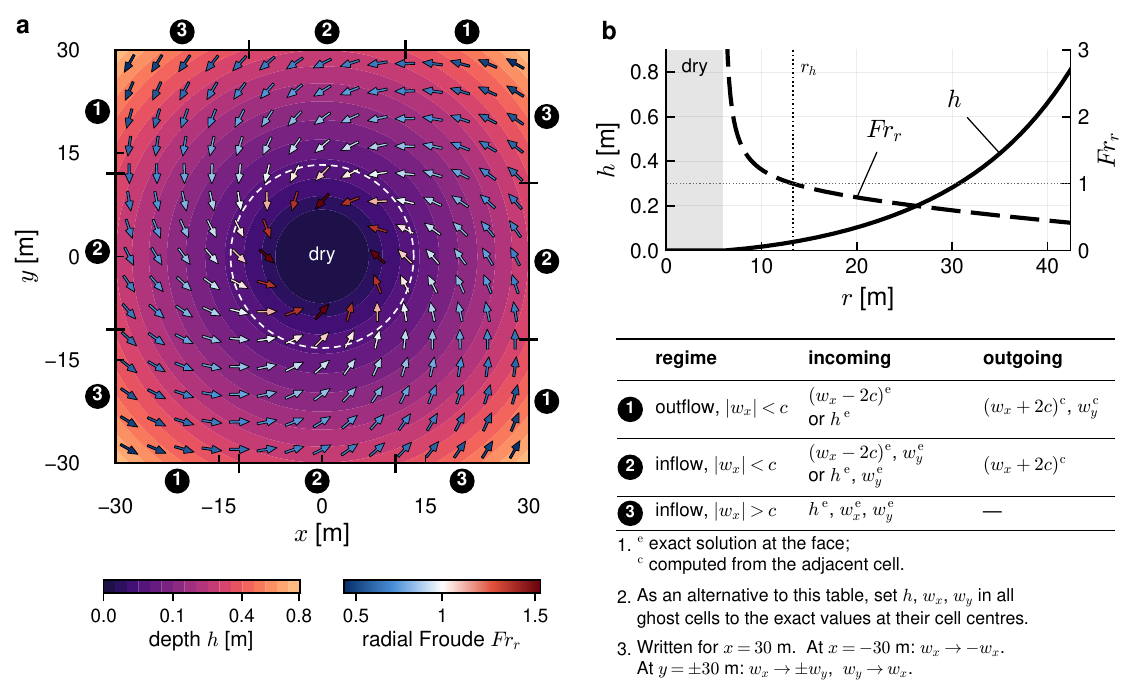}
	\caption{Draining vortex with Manning friction, for
		$\Gamma = A r^{3/2} e^{\beta r}$ with $A = 0.09~\mathrm{m^{1/2}\,s^{-1}}$,
		$\beta = 0.05~\mathrm{m^{-1}}$, $\mu = 0.1~\mathrm{s^{-1}}$, $r_1 = 6$~m and
		$g = 9.81~\mathrm{m\,s^{-2}}$, on $[-30, 30] \times [-30, 30]$~m.
		(a)~Depth $h$ with velocity arrows coloured by
		$\Fro_r$; the white dashed circle is the horizon $r_h = 13.29$~m. Circled numbers mark the
		boundary regions. (b)~Radial profiles of $h$ and $\Fro_r$, and the boundary treatment in each region.}
	\label{fig:manning}
\end{figure}

With a constant coefficient, Manning friction $-gn^2|\boldsymbol{u}|\boldsymbol{u}/h^{4/3}$ is singular at a dry edge reached at finite speed. If the roughness is instead the field
\begin{equation}
	n^2 = \frac{\mu\,h^{4/3}}{g\,|\boldsymbol{u}|},
	\label{eq:manning}
\end{equation}
the Manning force equals $-\mu\boldsymbol{u}$ and the solution remains exact. The roughness vanishes at the dry edge, where it compensates the factor $h^{-4/3}$, so the friction term is bounded in the exact solution but not in a numerical one, whose depth near the edge differs from the exact depth. The solution therefore tests the treatment of depth-dependent friction at a wet/dry front. Unlike the frictionless case, whose depth tends to $H$ far from the drain, this solution has no uniform far field, and the exact state must be imposed on the boundary. In addition, these friction solutions cannot be translated, because friction depends on the velocity relative to the bed and the equations change in a moving frame. 
Figure~\ref{fig:manning} provides an example of this solution as a benchmark. On the boundary, the velocity is defined in grid components
$w_x = u\cos\theta - v\sin\theta$ and $w_y = u\sin\theta + v\cos\theta$.
Each side splits into three regions according to direction of characteristics. The incoming quantities are evaluated from the exact solution, and
outgoing quantities from the computed solution in the adjacent cell (figure~\ref{fig:manning}b).
Alternatively, the ghost cells may be prescribed with the exact solution at their centres.

	\section{Stability Analysis}
	\label{sec:results}
	
	The draining (sink) solutions are linearly stable for all wavenumbers tested, unlike the smooth white hole solution (\S\,\ref{sec:methodology}). To verify these findings, we integrated (\ref{eq:swe}) for Case~B with a second-order Cartesian finite-volume scheme (MUSCL reconstruction with the minmod limiter, hydrostatic reconstruction \citep{Audusse2004}, SSP-RK2 time stepping and desingularised velocity recovery \citep{Kurganov2007}), using four numerical fluxes (HLLC \citep{Toro2001}, Roe \citep{Roe1981}, Rusanov and SLAU \citep{Shima2011}) on $[-3,3]^2$. The sink term is applied as $-(S/h)(h,hu,hv)$, which leaves $\boldsymbol{u}$ unchanged as in (\ref{eq:primitive}). The ghost cells outside the square hold the exact solution. In the white hole and jump runs, the full exact state is held in the outer two cell layers, which imposes more than the one condition a subcritical outflow needs.
	
	Existence of the horizon has a direct numerical consequence for the sink case. Every scheme produces a spurious discharge across $r_1$, and because that flow becomes trapped inside the horizon, it cannot leave and accumulates in such a way that the error grows linearly in time. We therefore make the core absorbing by a relaxation sink on the disc $D$: $r\le r_1$,
	\begin{equation}
		\partial_t h + \nabla\cdot(h\boldsymbol{u}) = -S - \alpha\chi_D h, \qquad
		\partial_t(h\boldsymbol{u}) + \nabla\cdot\big(h\boldsymbol{u}\otimes\boldsymbol{u} + \tfrac12 gh^2\mathsfbi{I}\big) = -S\boldsymbol{u} - \alpha\chi_D h\boldsymbol{u},
		\label{eq:absorb}
	\end{equation}
	where $\chi_D$ is the indicator of $D$ and $\alpha\to\infty$; in a discrete scheme this drains every cell entirely inside $r_1$ after each step. The exact solution is unchanged, since both its depth on $D$ and its flux $2\pi q(r_1)$ into $D$ vanish. Because no outgoing signal crosses the horizon, the treatment of the core cannot affect the flow outside $r_h$. The rate $L$ at which flow is removed then measures the spurious discharge across $r_1$.
	
	With the absorbing core every quantity reaches a steady state by $t\approx4$ for all four fluxes. Started from rest, the flow reaches the exact solution, with errors within 8\,\% of those obtained when starting from the exact state, by $t=30$ at $N=120$. Over $N=60$, 120 and 240 cells across the domain, the depth error converges at order 1.7 to 2.2 and the spurious discharge $L/2\pi q_\infty$ at order 1.9 to 2.9, falling to about 0.05\,\% at $N=240$ for the least dissipative fluxes. The jump at $r_j=2$ remains within half a cell of its exact radius and circular to about a tenth of a cell, with no carbuncle, and the translating vortex trails its exact centre by about 2\,\% of a cell after travelling four sink radii.  The smooth white hole has no restoring mechanism, and numerical errors are amplified at the horizon. It therefore tests whether a scheme can maintain an unstable state. Every flux tested maintains it: the errors become steady by $t\approx5$ and the $L_1$ depth error converges at order 1.5 to 1.9 between $N=120$ and 240. The largest error occurs at the horizon and converges more slowly, at order 1.1 to 1.5: the horizon compresses incoming disturbances to the grid scale, where only numerical dissipation damps them and the limiter reduces the scheme to first order.  The horizon error and its order should therefore be reported separately, since a scheme with too little dissipation there could show growth or noise at $r_h$ that the global error masks. For the same reason the smooth white hole should not be perturbed: a disturbance large enough to steepen can drive the flow toward a jump state, and the result would then measure the disturbance rather than the scheme. The jump state, in which incoming waves do not reach the horizon, is the robust white hole test.
	
	In these solutions every error can be attributed to the scheme: any change outside $r_h$ caused by the treatment inside it is numerical, since no outgoing signal crosses the horizon, and any departure from the stable reference states is numerical error. A single family of benchmark solutions therefore gives error measures in the low-Froude far field, across the transcritical transition, in the supercritical ring and at the wetting drying front, together with the conservation errors in the total head $H$ and the circulation $\Gamma$, the errors in $r_h$ and $r_e$, the grid-orientation error (the $m=4$ azimuthal component of the depth error) and the spurious discharge across $r_1$.
	
	\section{A further unsteady 2D benchmark for the shallow water equations}
	\label{sec:hump}
	
	To test how the vortex scatters waves, we disturbed the steady state of Case B with a small Gaussian hump (amplitude $10^{-3}$, width $0.25r_2$, centred at $(2r_2,0)$). For each azimuthal wavenumber $m=0$--44, we solved the linearised equations with a spectral method in $r$. The inner boundary of the domain lies inside the horizon, where both characteristic speeds point inward, so no boundary condition is needed there. The outer boundary, at $16r_2$, lets outgoing waves leave; any wave it does reflect cannot reach the gauges before $t\approx19.7$. A solver compared with this reference has boundaries of its own, which reflect waves and pollute the solution; the comparison therefore stops at $t=10$, before waves reflected from a square of half-width $10r_2$ can reach the gauges, or earlier on a smaller domain. As a convergence check, raising the resolution from $m\le44$ and degree 24 to $m\le52$ and degree 32 changed the gauge records by at most $2.5\times10^{-6}$ of their peak.
	
\begin{figure}
		\centering
		\includegraphics[width=0.8\textwidth]{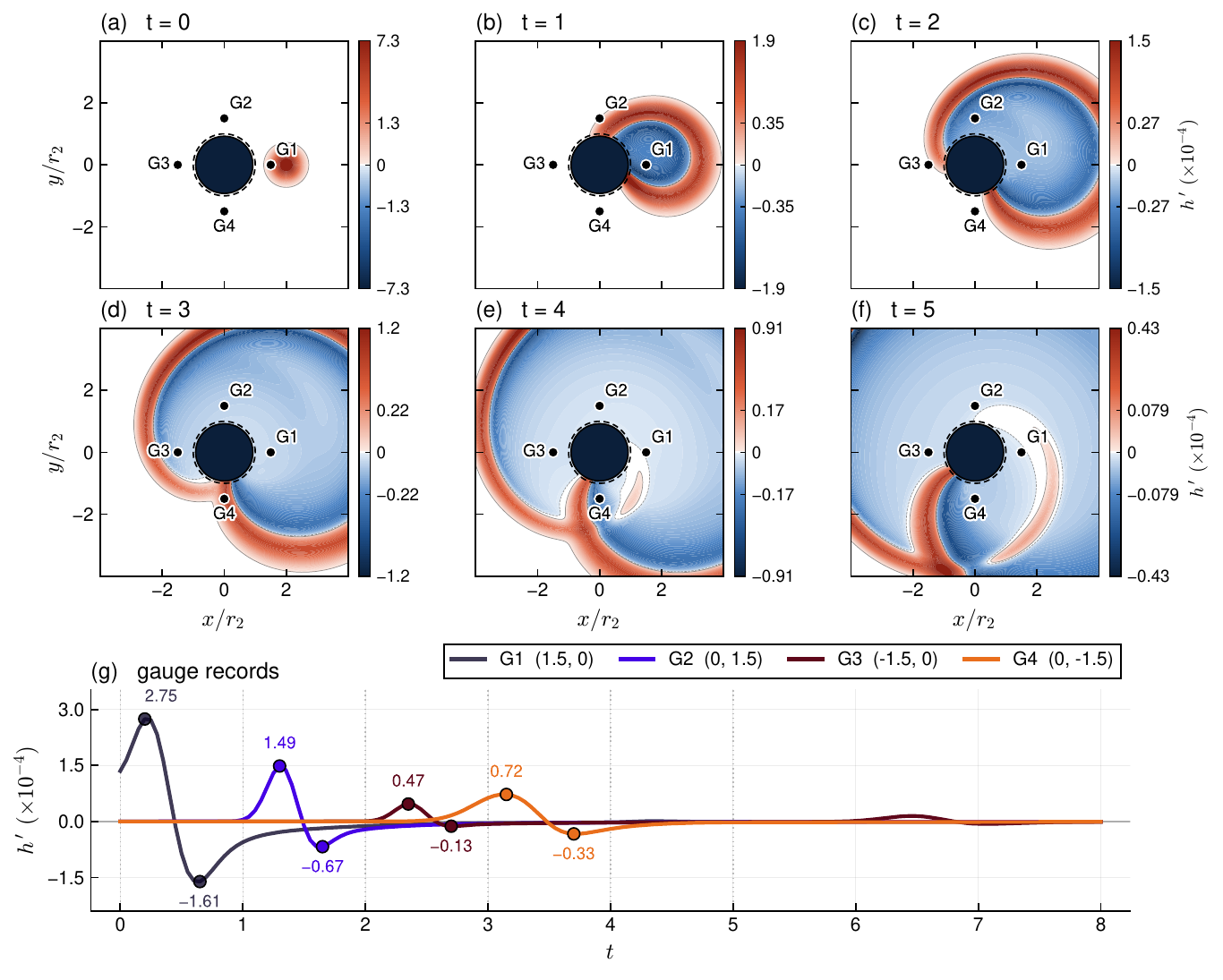}
		\caption{Response of Case B, a counterclockwise vortex, to a Gaussian hump. (\textit{a--f}) snapshots of $h-h_{\mathrm{steady}}$; (\textit{g}) spectral reference records at G1--G4 with the maximum and minimum of each record marked.}
		\label{fig:hump}
	\end{figure}

	Four gauges on $r=1.5r_2$ record the response (figure~\ref{fig:hump}). The records show two ways in which the vortex acts as an analogue black hole. First, the rotation drags the waves round, as a rotating black hole drags light: G2 and G4 lie a quarter-turn ahead of and behind the drain at the same distance from the hump, yet the wave peaks at G2 at $t=1.31$ and at G4 only at $t=3.13$, with half the amplitude. Second, the horizon absorbs part of the wave: waves that reach it are carried inward and never return. G3, behind the drain, has the smallest peak because the waves that reach it pass closest to the horizon.
	
	\section{Conclusions}
	\label{sec:conclusions}
	
	A sink that removes fluid together with its momentum cancels from the momentum equation; consequently, the total head and the circulation of a draining vortex remain constant while the discharge varies with radius. The resulting exact solutions cross critical depth smoothly at an event horizon and end at a dry core reached at finite speed. Reversing the sink gives a white hole that is linearly unstable to incoming waves, but whose outflow can end in an exact rotating hydraulic jump that keeps these waves from the horizon. With linear bottom friction the same inverse construction gives further exact solutions, including ones with a Manning roughness field and a wet/dry front. The sink solutions and the jump are linearly stable and attract numerical solutions started from rest. Together they form a 2D benchmark in which low Froude, transcritical, supercritical and wet/dry flow coexist on a flat bed. A survey of stability across the admissible region remains to be done.
	
	\backmatter{Funding}No funding was received for this research.

	\backmatter{Declaration of interests}The author reports no conflict of interest.

	\backmatter{Data availability statement}The code implementing the exact solutions, and the gauge time series
		from the wave-response example, are openly available at
		\url{https://github.com/B-Nazari/transcritical-exact-2D-SWE}.

	\vspace{1ex}
	\bibliographystyle{plainnat}
	\bibliography{references}

@article{Audusse2004,
  author  = {Audusse, E. and Bouchut, F. and Bristeau, M.-O. and Klein, R. and Perthame, B.},
  title   = {A fast and stable well-balanced scheme with hydrostatic reconstruction for shallow water flows},
  journal = {SIAM J. Sci. Comput.},
  volume  = {25},
  pages   = {2050--2065},
  year    = {2004}
}

@article{Churilov2019,
  author  = {Churilov, S. and Stepanyants, Y.},
  title   = {Scattering of surface shallow water waves on a draining bathtub vortex},
  journal = {Phys. Rev. Fluids},
  volume  = {4},
  pages   = {034704},
  year    = {2019}
}

@article{Delestre2013,
  author  = {Delestre, O. and Lucas, C. and Ksinant, P.-A. and Darboux, F. and Laguerre, C. and Vo, T.-N.-T. and James, F. and Cordier, S.},
  title   = {{SWASHES}: a compilation of shallow water analytic solutions for hydraulic and environmental studies},
  journal = {Int. J. Numer. Meth. Fluids},
  volume  = {72},
  pages   = {269--300},
  year    = {2013}
}

@article{Jannes2011,
  author  = {Jannes, G. and Piquet, R. and Ma{\"i}ssa, P. and Mathis, C. and Rousseaux, G.},
  title   = {Experimental demonstration of the supersonic--subsonic bifurcation in the circular jump: a hydrodynamic white hole},
  journal = {Phys. Rev. E},
  volume  = {83},
  pages   = {056312},
  year    = {2011}
}

@article{Ketcheson2022,
  author  = {Ketcheson, D. I. and Quezada de Luna, M.},
  title   = {Numerical simulation and entropy dissipative cure of the carbuncle instability for the shallow water circular hydraulic jump},
  journal = {Int. J. Numer. Meth. Fluids},
  volume  = {94},
  number  = {6},
  pages   = {655--677},
  year    = {2022},
  doi     = {10.1002/fld.5070}
}

@article{Kurganov2007,
  author  = {Kurganov, A. and Petrova, G.},
  title   = {A second-order well-balanced positivity preserving central-upwind scheme for the {S}aint-{V}enant system},
  journal = {Commun. Math. Sci.},
  volume  = {5},
  pages   = {133--160},
  year    = {2007}
}

@misc{Ricchiuto2021,
  author       = {Ricchiuto, M. and Torlo, D.},
  title        = {Analytical travelling vortex solutions of hyperbolic equations for validating very high order schemes},
  howpublished = {arXiv:2109.10183},
  year         = {2021}
}

@article{Roe1981,
  author  = {Roe, P. L.},
  title   = {Approximate {R}iemann solvers, parameter vectors, and difference schemes},
  journal = {J. Comput. Phys.},
  volume  = {43},
  pages   = {357--372},
  year    = {1981},
  doi     = {10.1016/0021-9991(81)90128-5}
}

@article{Schutzhold2002,
  author  = {Sch{\"u}tzhold, R. and Unruh, W. G.},
  title   = {Gravity wave analogues of black holes},
  journal = {Phys. Rev. D},
  volume  = {66},
  pages   = {044019},
  year    = {2002}
}

@article{Shima2011,
  author  = {Shima, E. and Kitamura, K.},
  title   = {Parameter-free simple low-dissipation {AUSM}-family scheme for all speeds},
  journal = {AIAA J.},
  volume  = {49},
  number  = {8},
  pages   = {1693--1709},
  year    = {2011}
}

@book{Toro2001,
  author    = {Toro, E. F.},
  title     = {Shock-Capturing Methods for Free-Surface Shallow Flows},
  publisher = {Wiley},
  year      = {2001}
}

@article{Visser1998,
  author  = {Visser, M.},
  title   = {Acoustic black holes: horizons, ergospheres and {H}awking radiation},
  journal = {Class. Quantum Grav.},
  volume  = {15},
  pages   = {1767--1791},
  year    = {1998}
}

@article{liang2010flood,
  author  = {Liang, Q.},
  title   = {Flood simulation using a well-balanced shallow flow model},
  journal = {J. Hydraul. Engng},
  volume  = {136},
  number  = {9},
  pages   = {669--675},
  year    = {2010},
  doi     = {10.1061/(ASCE)HY.1943-7900.0000219}
}

@article{wang20112d,
  author  = {Wang, Y. and Liang, Q. and Kesserwani, G. and Hall, J. W.},
  title   = {A {2D} shallow flow model for practical dam-break simulations},
  journal = {J. Hydraul. Res.},
  volume  = {49},
  number  = {3},
  pages   = {307--316},
  year    = {2011}
}

@article{martinez2018towards,
  author  = {Mart{\'\i}nez-Aranda, S. and Fern{\'a}ndez-Pato, J. and Caviedes-Voulli{\`e}me, D. and Garc{\'\i}a-Palac{\'\i}n, I. and Garc{\'\i}a-Navarro, P.},
  title   = {Towards transient experimental water surfaces: a new benchmark dataset for {2D} shallow water solvers},
  journal = {Adv. Water Resour.},
  volume  = {121},
  pages   = {130--149},
  year    = {2018}
}

@article{DeMarchi1934,
  author  = {De Marchi, G.},
  title   = {Saggio di teoria del funzionamento degli stramazzi laterali},
  journal = {L'Energia Elettrica},
  volume  = {11},
  number  = {11},
  pages   = {849--860},
  year    = {1934}
}
	
\end{document}